\documentclass[%
 sor,
 jor,
 amsmath,amssymb,
 reprint,%
author-numerical,%
]{revtex4-2}

\usepackage{graphicx}% Include figure files
\usepackage{dcolumn}% Align table columns on decimal point
\usepackage{bm}% bold math
\usepackage[hidelinks]{hyperref}
\usepackage{cleveref}

\usepackage[french, english]{babel}

\begin{document}

\preprint{AIP/123-QED}

\title{Pressure-induced deformation of \texorpdfstring{\\}{ }leaf-inspired cellular bilayers}

\author{Morten Opstrup Andersen}
\affiliation{Department of Mechanical and Production Engineering, Aarhus University, Katrinebjergvej 89F, 8200 Aarhus N, Denmark.}

\author{Lamha Kumar}%
\affiliation{Department of Plant Science, Faculty of Agricultural and Environmental Sciences, McGill University, Montreal, Canada.}%

\author{Aleca Borsuk}%
\affiliation{New York Botanical Garden, 2900 Southern Boulevard, 10458 Bronx New York, US.}%

\author{Craig Brodersen}%
\affiliation{Yale School of the Environment, Yale University, New Haven, Connecticut, USA.}%

\author{Anja Geitmann}%
\affiliation{Department of Plant Science, Faculty of Agricultural and Environmental Sciences, McGill University, Montreal, Canada.}%

\author{Matteo Pezzulla}
\email{matt@mpe.au.dk}
\affiliation{Department of Mechanical and Production Engineering, Aarhus University, Katrinebjergvej 89F, 8200 Aarhus N, Denmark.}%

\date{\today}% It is always \today, today,

\begin{abstract}
Changes in hydration alter turgor pressure in plant tissues and how cell-scale inflation produces leaf bending remains poorly understood. We develop geometrically nonlinear, two-dimensional models of a leaf-inspired bilayer with a palisade-like layer of elongated cells bonded to a porous spongy-like layer. Under pressure, the isolated palisade-like layer can lengthen or shorten along the lamina depending on the cell aspect ratio, even as the cell lumens enlarge. The spongy-like layer expands along the lamina, with similar free stretches across the three packings studied. When the layers are bonded, varying the palisade-cell aspect ratio can reverse the free-strain mismatch and hence the bending direction. At a fixed mismatch, layer thickness and stiffness control the magnitude of curvature. A Timoshenko bilayer model using pressure-dependent tangent moduli captures the reversal observed in finite-element simulations, with good quantitative agreement in terms of curvature magnitude. These results provide a testable mechanism for leaf bending and design principles for pressure-actuated cellular materials.
\end{abstract}

%Use showkeys class option if keyword
\maketitle

\section{Introduction}
%\textcolor{red}{CHECK ALL CAPTIONS, CITATIONS, AFFILIATIONS, FUNDING, PROOFREAD THE ENTIRE DRAFT}

Hydrostatic pressure is a defining mechanical load in plants and fungi. In plant tissues, turgor places the cell wall in tension, stiffens compliant cellular assemblies and couples cell geometry to tissue-scale form \cite{Niklas1989,VellaDominic2012,Qiu2022,Lacorre2024,Chandler2025}. Cell shape is therefore not merely a geometric detail: under pressure it controls the magnitude and direction of wall stresses, and may itself be regulated during morphogenesis to limit those stresses \cite{Sapala2018}. Changes in hydration and turgor can consequently alter both the dimensions and the effective stiffness of a tissue.

Plant leaves provide a particularly clear example of this coupling. A typical dorsiventral lamina contains densely packed, elongated palisade cells beneath the upper epidermis, with their long axes approximately normal to the epidermis, and a more porous spongy mesophyll toward the lower surface. The spongy mesophyll is not simply random: comparative three-dimensional imaging reveals both ordered honeycomb-like networks and less ordered isotropic architectures across species \cite{Borsuk2022,Zhang2021,Treado2022}. Epidermal and vascular tissues also contribute to leaf function and mechanics, and the venation network can substantially reinforce the lamina \cite{RothNebelsick2001}. Here we isolate the palisade and spongy mesophyll layers to ask how their contrasting cell shapes and packing translate pressure changes into bending of the leaf.

The same question belongs to the mechanics of cellular and architected solids. Cellular structures achieve high stiffness-to-weight ratios, but their response depends strongly on topology: highly connected architectures are typically stretching dominated, whereas less connected networks deform primarily by bending and are more susceptible to buckling \cite{Gibson1982,Deshpande2001}. Internal pressure adds a controllable prestress that can delay wall buckling and modify effective elastic properties \cite{Falk1958,Nilsson1958,Andersen2026}. Connectivity that is advantageous for load bearing, however, can restrict the kinematic mechanisms required for actuation \cite{Pronk2017}. This trade-off places pressurized cellular tissues naturally within the broader framework of flexible mechanical metamaterials \cite{Bertoldi2017,Overvelde2017}.

Pressure also offers a direct route from architecture to motion. Pneumatic networks in soft robots generate large, distributed deformations with relatively simple inputs \cite{Shepherd2011,Mosadegh2014,Gorissen2017}, while pressurized honeycombs and lattices use the geometry of their cells to control macroscopic strain \cite{Guiducci2014,Pasquier2022,Faltus2026}. In baromorphs, spatially patterned inflatable channels transform initially flat sheets into programmed three-dimensional shapes \cite{Siefert2019}; core--shell inflatables and other deployable networks similarly exploit pressure-dependent geometry and stiffness \cite{Jones}. These systems demonstrate that cell shape, connectivity and spatial organization can be design variables.

Most studies of pressure-sensitive cellular solids focus on a single architecture or on effective properties under a uniform pressure. A leaf instead combines mechanically dissimilar cellular layers. Because palisade and spongy mesophyll cells do not usually undergo the same free in-plane stretch under a common change of pressure, bonding the layers produces a differential strain and hence a bending moment. This is the pressure-driven analogue of the classical mismatched bilayer \cite{Timoshenko1925,Liu2015}; related incompatibilities underlie growth-induced bending and wrinkling \cite{Liang2009,Huang2018,Wang2024}. In this bilayer picture, the direction of bending is set by which layer has the greater free longitudinal strain. The magnitude of bending depends on the strain mismatch and on the thickness and stiffness of each layer. We therefore hypothesize that leaves of different species may bend in opposite directions under comparable changes in turgor if differences in mesophyll architecture reverse the ordering of the two free strains.

To test this mechanism, we study a two-dimensional cross-section of an idealized leaf. We first quantify the pressure-induced deformation of representative palisade and spongy unit cells, retaining the geometric parameters that distinguish their aspect ratio, wall slenderness, packing and free boundary. We then treat the resulting layer responses as the constituents of a bonded bilayer and examine how pressure, cellular architecture and the palisade-to-spongy thickness ratio determine the curvature. The model is not intended as a species-specific reconstruction; instead, it isolates the minimal mechanical ingredients needed to identify when curvature changes sign.

This framework has two complementary uses. Biologically, it provides a testable route by which variation in mesophyll anatomy could contribute to contrasting leaf-bending responses during hydration and dehydration. From a materials perspective, it converts the same mechanism into a design rule: selecting cellular architecture and layer thickness offers a way to program the direction, magnitude and possible reversal of curvature in lightweight pneumatic metamaterials. The leaf is thus used not only as an object to be understood, but also as a template for pressure-responsive layered structures.

The paper is structured as follows: Section 2 defines the analytical and finite element models and their boundary conditions. Section 3 characterizes the pressure response of the individual cellular layers and the resulting bilayer curvature. Section 4 discusses the biological interpretation, the limitations of the two-dimensional idealization, and the implications for engineered pressure-actuated materials.

\section{Method}
\begin{figure*}[htb]
    \centering
    \includegraphics[width=\linewidth]{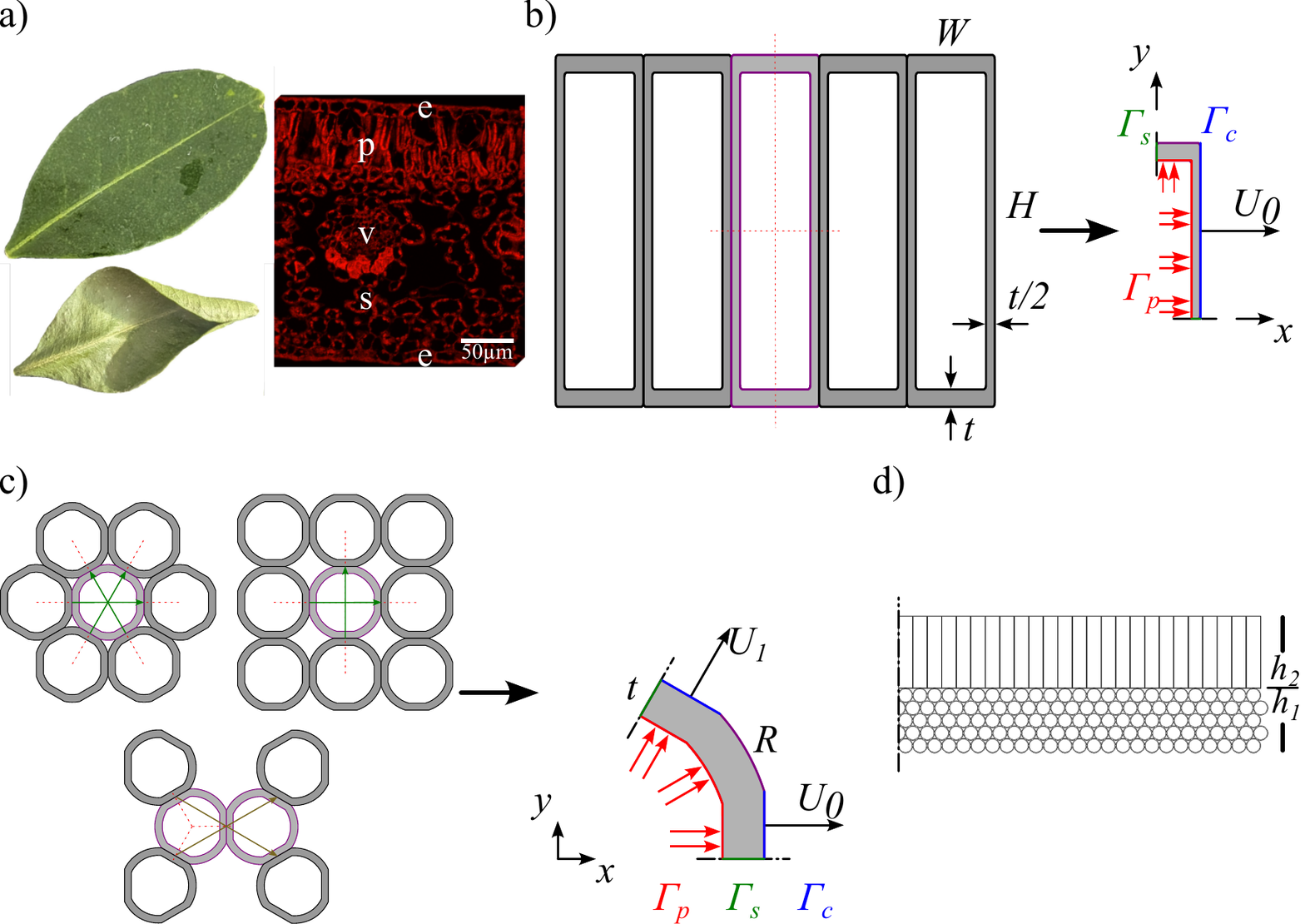}
    \caption{Cell geometries and reduced unit-cell models. (a) Images of the adaxial surface of a \textit{Citrus japonica} leaf in the well-hydrated and dehydrated states. The cross-sectional image on the right highlights the presence of cells with different sizes and shapes. Epidermal cells (e) are located at the surfaces, while the elongated cells below the upper epidermis form the palisade mesophyll (p). The circular cluster of densely packed cells is the vascular bundle (v). The remaining cells form the spongy mesophyll (s).     
    (b) Rectangular palisade cells defined by the height $H$, width $W$, and wall thickness $t$. The continuous structure is shown on the left in a cross-sectional view. An RVE is shown in lighter gray with the symmetry axes in dotted red. The full RVE is used for determining effective properties, while the symmetry-reduced unit cell is used for stretches and area calculations. Notice the anticlinal walls are half the thickness for each cell, achieving the same combined thickness as the periclinal walls. The contact boundary $\Gamma_c$ is shown in blue, the symmetry boundaries $\Gamma_s$ in green and the traction boundary $\Gamma_p$ in red.
    (c) The different packings considered are shown. The upper left shows the triangular packing, the upper right shows the square packing, and the bottom shows the hexagonal packing. The RVEs are represented in lighter gray. The RVE is a single cell for the square and triangular packing, while the hexagonal packing uses two cells. The boundary pairs of each RVE are shown with green arrows. On the right a symmetry-reduced model is shown with colored boundaries as in b).  
    (d) Bilayer composed of a palisade top layer of height $h_2$ and a spongy bottom layer of height $h_1$. 
    %(e) Circular cell and geometric parameters. 
    %(f) Symmetry-reduced sector used for the circular-cell calculations; the curved arc is free and the straight segments represent cell--cell contact.
    }
    \label{fig:Figure1}
\end{figure*}

We investigate the quasi-static mechanical response of pressurized cellular tissues using two-dimensional finite-element models. The cell wall is represented by an isotropic, linear-elastic solid with Young's modulus $E$ and Poisson's ratio $\nu$, while geometric nonlinearity is retained to capture finite rotations and the large wall displacements produced by pressure. Plane strain is assumed in the out-of-plane direction. Quantities common to both cellular architectures are the normalized pressure and cell lumen area,
\begin{equation}
    \bar P=\frac{P}{E},\qquad A^*=\frac{A}{A_0},
    \label{eq:commonMeasures}
\end{equation}
where $A_0$ and $A$ are the initial and current lumen areas, respectively. 

The displacement field is $\mathbf{u}=u_x\mathbf{e}_x+u_y\mathbf{e}_y$, and the traction on a boundary with outward unit normal $\mathbf{n}$ is $\mathbf{t}=\boldsymbol{\sigma}\mathbf{n}$. Pressure is prescribed on the lumen as a follower load,
\begin{equation}
    \boldsymbol{\sigma}\mathbf{n}=-P\mathbf{n}
    \qquad \text{on }\Gamma_p,
    \label{eq:pressureBC}
\end{equation}
so that the load direction follows the deformed wall. Although turgor is generated by a nearly incompressible fluid, pressure is prescribed here. This is an isobaric idealization appropriate when fluid transport can adjust cell volume over the deformation timescale. Rapid loading with negligible transport would instead require an approximately isochoric fluid--structure formulation \cite{Lacorre2024}.

Two further boundary conditions are used in both reduced cells. On a mirror-symmetry boundary $\Gamma_s$, the normal displacement vanishes, and the tangential traction is zero:
\begin{equation}
    \mathbf{u}\cdot\mathbf{n}_s=0,
    \qquad
    (\boldsymbol{\sigma}\mathbf{n}_s)\cdot\mathbf{t}_s=0
    \qquad \text{on }\Gamma_s.
    \label{eq:symmetryBC}
\end{equation}
On a straight cell--cell contact segment $\Gamma_{c,j}$, the interface remains planar and may translate freely in its normal direction. Its spatially uniform translation $U_j$ is determined by equilibrium:
\begin{equation}
\begin{aligned}
    \mathbf{u}\cdot\mathbf{n}_j &= U_j &&\text{on }\Gamma_{c,j},\\
    (\boldsymbol{\sigma}\mathbf{n}_j)\cdot\mathbf{t}_j &=0 &&\text{on }\Gamma_{c,j},\\
    \int_{\Gamma_{c,j}}(\boldsymbol{\sigma}\mathbf{n}_j)\cdot\mathbf{n}_j\,\mathrm{d}s&=0.&&
\end{aligned}
\label{eq:freeExpansionBC}
\end{equation}
The first condition keeps the interface flat as it translates. In the mirror-symmetric free-expansion mode considered here, the neighbouring cells have matching tangential displacements by reflection, and the tangential traction vanishes. The reduced boundary condition therefore reproduces the bonded interface for this deformation mode. The third condition expresses normal force balance across the interface for a tissue free of external loads or confinement.

Regarding the linear-elastic material model, the maximum principal stresses and strains for spherical shells are given by $\sigma_{\theta\theta}\sim PR/t$ and $\varepsilon_{\theta\theta}\sim PR/(Et)$, which for $P/E=0.001$ and $R/t=50$ yields $\varepsilon_{\theta\theta}\sim5\%$. Later analysis with FE-models shows strains of the same order of magnitude. The magnitude of the strains is still small enough to be evaluated with a linear elastic material especially considering the majority of our results will be made with lower $R/t$-values.

\subsection{Palisade-like cells}\label{sec:palisadeMethod}
The palisade mesophyll is represented by a one-dimensional row of identical rectangular cells (\cref{fig:Figure1}b). We adopt the naming from botany with anticlinal walls being the vertical walls and periclinal the horizontal. Each cell has height $H$, width $W$, and wall thickness $t$ for the periclinal walls. Each anticlinal wall is shared by two adjacent cells and has a total thickness $t$. The geometry and longitudinal deformation are described by
\begin{equation}
    \chi=\frac{R}{t}=\frac{W}{2t},\qquad
    \mathcal{A}=\frac{W}{2H},\qquad
    \lambda=1+\frac{U_0}{W/2},
    \label{eq:nondimensional}
\end{equation}
where $R=W/2$ is the characteristic in-plane radius and $U_0$ is the displacement of the right contact plane. The symmetry-reduced unit cell includes half of the shared wall between the lumen and the contact plane, of thickness $t/2$ as seen in \cref{fig:Figure1}b).
The horizontal cut at the cell centreline satisfies Eq.~\eqref{eq:symmetryBC}. The shared anticlinal wall $\Gamma_R$ satisfies Eq.~\eqref{eq:freeExpansionBC} with $\mathbf{n}_R=\mathbf{e}_x$ and translation $U_0$. 

The palisade cell is discretized with 4 elements across the thickness of the periclinal bars and two across the anticlinal, ensuring converged results. The elements are quadratic serendipity quads. 

\subsection{Spongy-like cells}\label{sec:spongyMethod}
The spongy mesophyll is represented by circular cells arranged in regular packings (\cref{fig:Figure1}c). A symmetry-reduced sector has exterior radius $R$, wall thickness $t$, and sector angle $\Theta$; its wall slenderness is $R/t$. The choices $\Theta=\pi/3$, $\pi/2$, and $2\pi/3$ generate the triangular, square, and three-neighbour hexagonal arrangements, respectively. Finite straight contact segments are introduced through the free-boundary fraction
\begin{equation}
    F=\frac{\theta_F}{\Theta},
    \label{eq:freeFraction}
\end{equation}
where $\theta_F$ is the angular extent of the curved, non-contacting wall. This parameter is motivated by the substantial increase in the non-contacting perimeter observed during spongy-mesophyll development \cite{Zhang2021,Bhola2026}.
The cell-packing nomenclature may appear counter-intuitive, since the triangular packing approaches a hexagon when $F\rightarrow0$ while the hexagonal packing approaches triangles; however, the naming is based on the centers, which trace triangles and hexagons for the triangular and hexagonal packings, respectively.

The two radial cuts satisfy Eq.~\eqref{eq:symmetryBC}. The vertical and inclined contact planes satisfy Eq.~\eqref{eq:freeExpansionBC} independently, with outward normals
\begin{equation}
    \mathbf{n}_0=\mathbf{e}_x,
    \qquad
    \mathbf{n}_{\Theta}=\cos\Theta\,\mathbf{e}_x+\sin\Theta\,\mathbf{e}_y.
    \label{eq:spongyNormals}
\end{equation}
Their unknown normal translations $U_0$ and $U_{\Theta}$ are introduced as global degrees of freedom and determined from the two resultant-force equations. Thus both contact planes remain compatible with the surrounding repeating arrangement while carrying no externally applied normal resultant.

The spongy cells are discretized with three elements through the cell-wall thickness for converged results. The elements are again quadratic serendipity quads.

\subsection{Plant material and imaging}
Mature leaves from healthy, well-watered plants of different plant species were excised and dried to categorize each species based on the direction of leaf curling. For microscopy, fresh leaves were sampled. Small sections of leaf tissue were embedded in resin following the protocol described in Bhola et al.~\cite{Bhola2026}. Semi-thin sections (2 µm) were prepared from the hardened resin using a Leica Ultracut ultramicrotome and stained with propidium iodide (PI).
Images were acquired using an upright ZEISS LSM 990 laser scanning confocal microscope equipped with an Airyscan 2 detection system and a Plan-Apochromat 20×/0.8 M27 objective. Propidium iodide fluorescence was excited using a 543 nm laser, and emitted fluorescence was collected over a detection range of 543--694~nm. Images were acquired using ZEISS ZEN software (version 3.12). Image acquisition was performed at a frame size of 512 × 398 pixels, with a Z-stack interval of 0.62 µm.
Z-stacks obtained from confocal imaging were converted into maximum intensity projections using Fiji (ImageJ) software. %(https://imagej.net/software/fiji/). 
Palisade mesophyll cell length and thickness were measured manually in Fiji by drawing measurement lines across individual cells.
Differences in palisade mesophyll cell length and width were assessed using analysis of variance (ANOVA), followed by Tukey's post hoc multiple-comparison test using R.

\section{Results}\label{sec:Results}

\subsection{Pressure response of rectangular cells}\label{sec:rectangularResults}
%% PALISADE RESULTS %%
\begin{figure*}[htb]
    \centering
    \includegraphics[width=\linewidth]{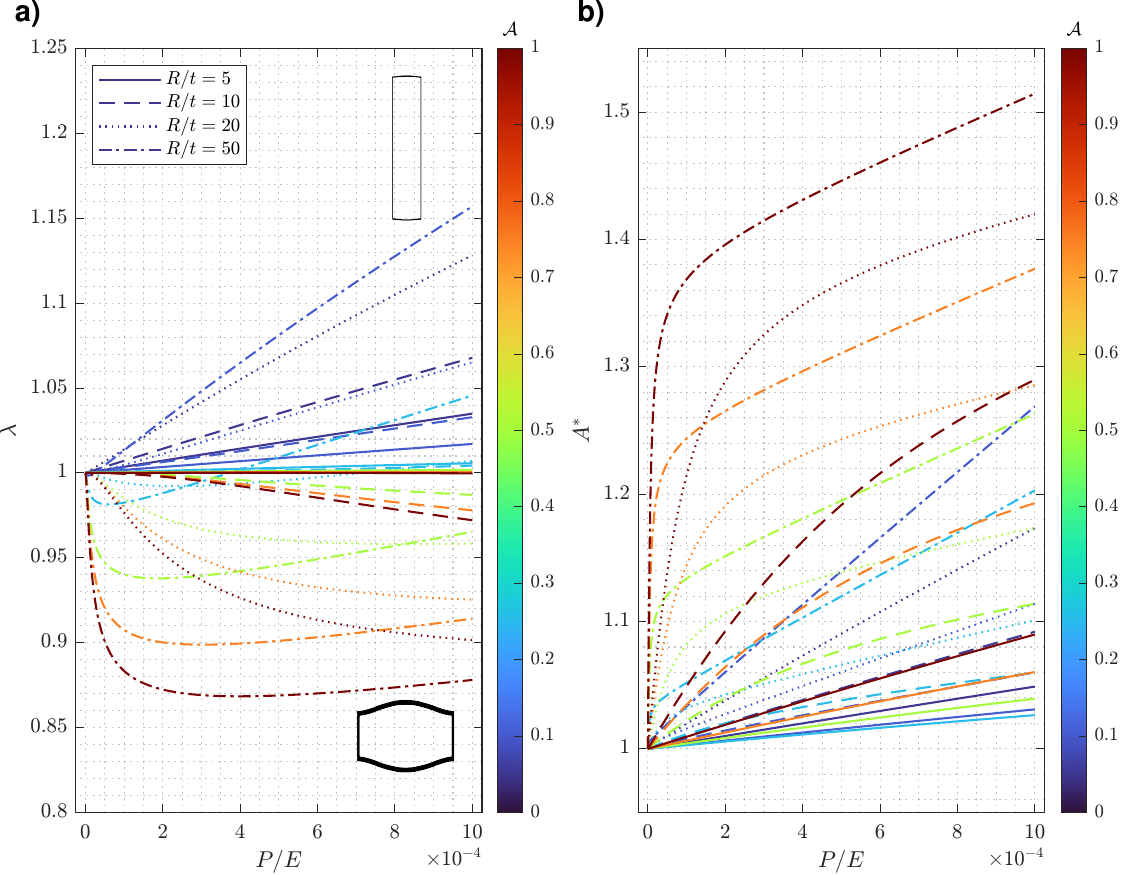}
    \caption{Pressure-induced deformation of the rectangular-cell model. Common for all plots are the different line styles, which correspond to different radius-to-thickness ratios, and the colors correspond to the aspect ratio $\mathcal{A}$ of the cell.  a) The stretch $\lambda$ of the cell in the $x$-direction as a function of the non-dimensional pressure for a Poisson ratio of $\nu=0.49$. A clear trend is seen where the cell will expand in the $x$-direction when $\mathcal{A}$ is low and contract when $\mathcal{A}$ is high. For thin-walled cells with higher $R/t$, they may initially contract (i.e., the slope is negative) before a subsequent stretch is resumed. 
    This behavior is related to the periclinal walls, which bulge more when $\mathcal{A}$ is large, the following gain in stretch is the cell wall stretching. The insets in the figure show $\mathcal{A}=0.1$ for the top figure and $\mathcal{A}=0.9$ for the bottom figure. In general, higher $\nu$ reduces the deformation. 
    b) Lumen area of the cell normalized by the original area vs $P/E$. The figure highlights that the stubby cells gain much more internal area when pressurized than the slender cells. This can again be attributed to the bulging of the periclinal walls.}
    \label{fig:Figure2}
\end{figure*}

\begin{figure*}[htb]
    \centering
    \includegraphics[width=\linewidth]{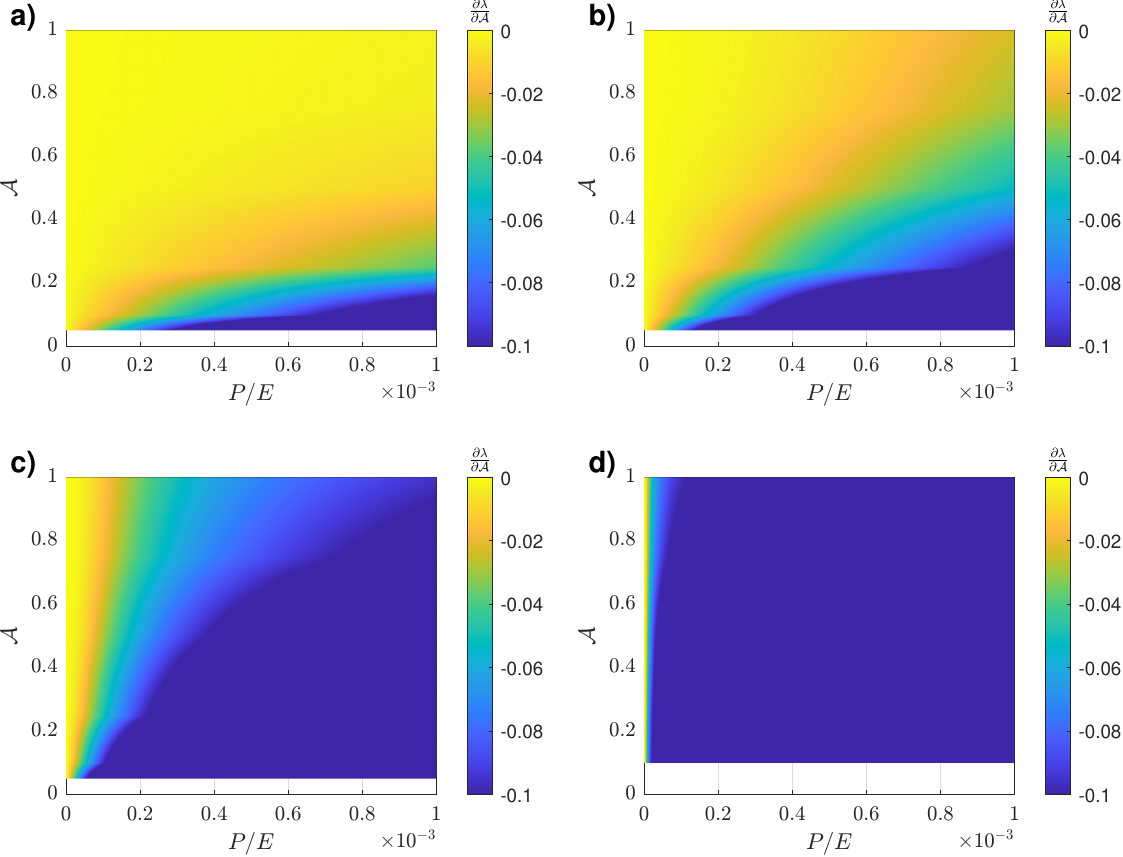}
    \caption{Sensitivity of the longitudinal stretch $\lambda_x$ to normalized pressure and wall slenderness for different rectangular-cell aspect ratios $\mathcal{A}$. All the sensitivities are evaluated for $\nu=0.49$. A negative value confirms that the stretch increases when the aspect ratio goes down. The figure highlights that also the wall thickness has a significant influence. Panels (a)--(d) show the gradient for $R/t=5$, $10$, $20$, and $50$, respectively. 
    }
    \label{fig:Figure3}
\end{figure*}

In a three-dimensional interpretation in which a palisade cell is approximated as a cylinder, $\mathcal{A}$ corresponds approximately to the radius-to-length ratio. The anatomical data collected in \cref{tab:leaves} motivate the range $0.05\leq\mathcal{A}\leq1$ considered here. The range of $R/t\in[5, 10, 20, 50]$ is similarly motivated by anatomical data collected in \cref{tab:Rt}. Although most reported cells exhibit $R/t$-ratios between 5 and 20, the inclusion of $R/t=50$ enables exploration of the membrane-dominated regime often assumed for cells in primary plant tissues in idealized models \cite{Nilsson1958}.

The results show that pressure does not necessarily expand the row in the $x$ direction. The sign of the longitudinal deformation is controlled primarily by $\mathcal{A}$: pressure tends to increase the spacing between slender cells, whereas sufficiently stubby cells contract as their periclinal walls bulge. Wall slenderness controls the magnitude of this deformation and becomes increasingly important as bending of the unsupported wall segments dominates the response. This sign change is the essential feature used below to reverse the curvature of the bilayer. In \cref{fig:Figure2}, we show for $\nu=0.49$ the stretches and normalized lumen areas associated with internal pressurization for different geometries, highlighting the dependence of the stretches on $\mathcal{A}$. In contrast, the lumen area always increases with pressurization. However, $\mathcal{A}$ still has a significant impact, as large values of the aspect ratios, and therefore increased bending of the horizontal walls give rise to more substantial increases in area. To quantify the sensitivity of the stretch to variations in the aspect ratio, we present in \cref{fig:Figure3} the gradient $\partial\lambda/\partial\mathcal{A}$ for different $R/t$. The figure shows that the gradient is negative throughout the parameter space, confirming an increase in stretch when the aspect ratio decreases. Consequently, it also shows that the effect is stronger for higher pressures and thin walls. This trend explains the effect seen in \cref{fig:Figure2}, where an increase in the stretch is seen after an initial contraction for the thin-walled cells with large aspect ratios.

\subsection{Pressure response of circular cells}\label{sec:circularResults}
%% SPONGY RESULTS %%
\begin{figure*}[htb]
    \centering
    \includegraphics[width=\linewidth]{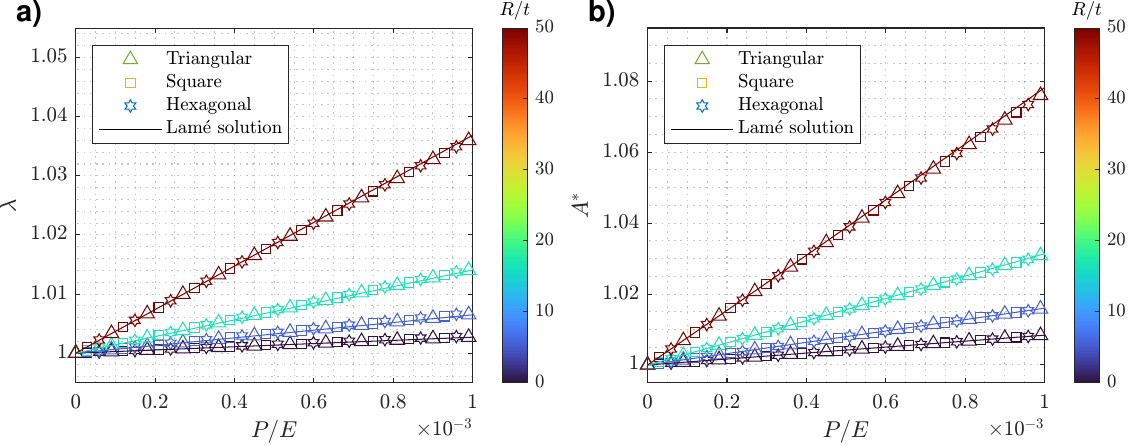}
    \caption{Pressure-induced deformation of circular cells in the triangular, square, and three-neighbour hexagonal arrangements. The colormap indicates the relative wall thickness $R/t$. All of the results presented have $F=0.8$ and $\nu=0.49$. a) The stretches with the marker of each packing defined by the legend b), The relative increase in area.  
    }
    \label{fig:Figure4}
\end{figure*}

The spongy mesophyll is represented by circular cells in three regular arrangements. For point contact, the triangular, square, and three-neighbour hexagonal arrangements have cell area fraction $\phi_c=A_{\textup{cell}}/A_{\textup{total}}$ yielding $\phi_{c}=\pi/(2\sqrt{3})\approx0.91$, $\pi/4\approx0.79$, and $\pi/(3\sqrt{3})\approx0.60$, respectively. Effectively, 9-40\% is intercellular airspaces, and although these represent two-dimensional area fractions of the cross-sectional area rather than three-dimensional volume fractions, they are broadly consistent with values found in leaves \cite{Borsuk2022,Fischer2026}. 

Finite contact segments are introduced through the free-boundary fraction $F$ defined in Eq.~\eqref{eq:freeFraction}. Decreasing $F$ replaces the curved free wall by flat cell--cell contact and makes the cell increasingly polygonal. Finite contacts are also consistent with the connected cell networks that emerge during spongy-mesophyll development \cite{Treado2022,Bhola2026}.

The circular cell calculations are compared with the Lam\'e solution for a thick-walled annulus \cite{Lame1852}. If we denote the inner and outer radii as $a$ and $b$, respectively, and the radial coordinate as $r$, the Lam\'e solution yields 

\begin{equation}\label{eq:Lame}
\begin{aligned}
\frac{\sigma_{rr}}{E}&=\frac{P}{E}\frac{a^2}{b^2-a^2}\left(1-\frac{b^2}{r^2}\right),\\
\frac{\sigma_{\theta\theta}}{E}&=\frac{P}{E}\frac{a^2}{b^2-a^2}\left(1+\frac{b^2}{r^2}\right),\\
\frac{u_{r}}{r}&=(1+\nu)\frac{P}{E}\frac{a^2}{b^2-a^2}\left[(1-2\nu)+\frac{b^2}{r^2}\right],\\
\lambda_{R}&=1+(1+\nu)\frac{P}{E}\frac{a^2}{b^2-a^2}\left[2-2\nu\right],\\
\lambda_{\theta\theta}&=1+(1+\nu)\frac{P}{E}\frac{a^2}{b^2-a^2}\left[(1-2\nu)+\frac{b^2}{r^2}\right],
\end{aligned}
\end{equation}
where we assumed that the internal pressure is $P$ while the external pressure is zero.
The radial displacement is $u_r=\mathbf{u}\cdot\mathbf{e}_r$. The outer-wall stretch $\lambda_R$ equals the hoop stretch $\lambda_{\theta\theta}$ evaluated at $r=b$. %\textcolor{red}{has $u_r$ been defined} 
For the lumen boundary, the corresponding area ratio is
\begin{equation}
    A^*=\lambda_{\theta\theta}(a)^2.
    \label{eq:LameArea}
\end{equation}

Equation~\eqref{eq:Lame} serves as a small-strain elastic reference, while the finite-element model retains the geometrically nonlinear kinematics used throughout the numerical study.

Across the range for which all three continuation problems converge, the pressure-induced lumen-area change and free macroscopic stretch depend only weakly on the arrangement as seen in \cref{fig:Figure4}. They also remain close to the Lam\'e solution for an isolated annulus, showing that the leading-order expansion is governed mainly by inflation of the curved wall. This agreement should not be interpreted as a general statement that packing is mechanically irrelevant: the same arrangements may have markedly different incremental stiffnesses and directional responses under applied macroscopic loading.

\begin{figure}
    \centering
    \includegraphics[width=\linewidth]{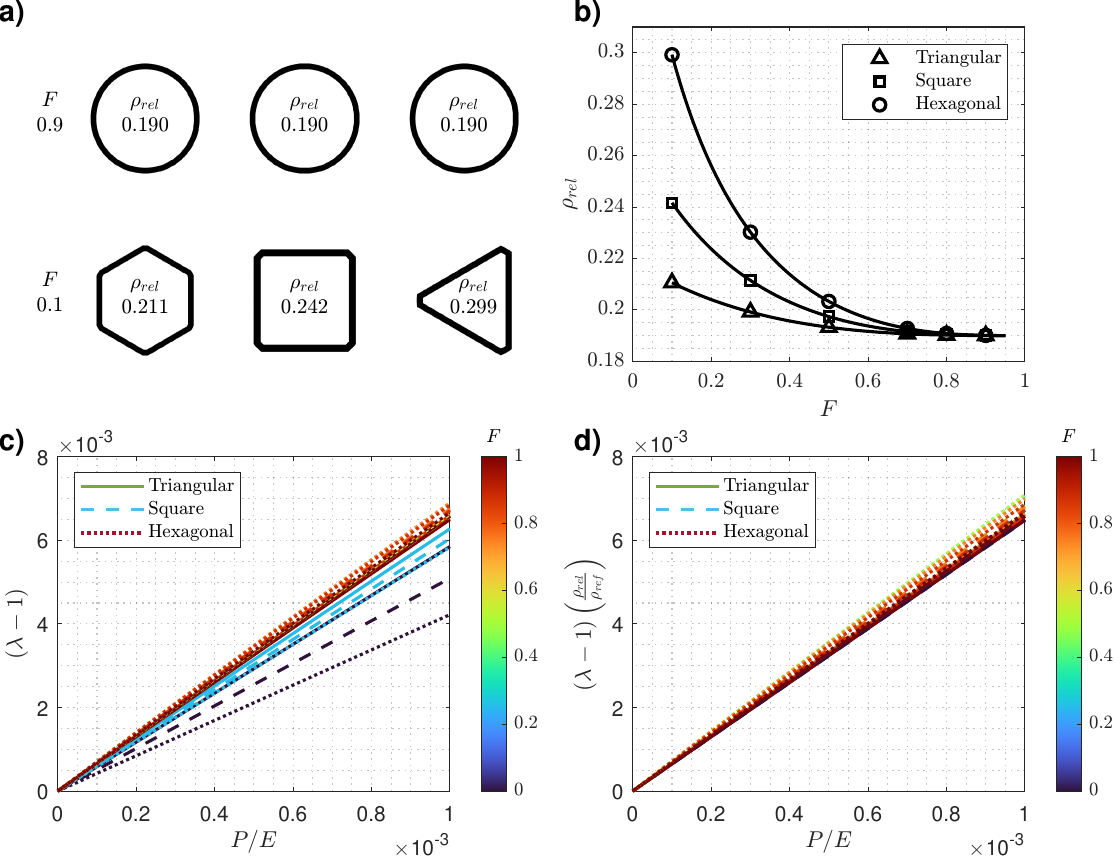}
    \caption{Influence of the free-boundary fraction $F$ on the deformation of the circular-cell architectures. All the cells have $R/t=10$ and are evaluated for a fixed unit radius, $R=1$. a) The different arrangements for values of $F=0.9$ and $F=0.1$, showing how cells go from almost perfect circles towards hexagons, squares and triangles. b) The relative density of the arrangements is shown as a function of $F$ highlighting similar relative density for high values of $F$, while a significant difference is present for low values of $F$. c) The cell stretches, re-centered around 0 for the comparison with a normalized version. The low values of $F$ show significant deviations between the arrangements, while the cells with higher $F$ seem to be converging. d) The re-centered stretches are normalized by the relative density divided by a reference density in an attempt to improve the agreement of the results between the cells. 
    }
    \label{fig:Figure5}
\end{figure}

The dependence on $F$ and also the weak dependence on arrangement for free expansion can be seen in \cref{fig:Figure5}. A quite small difference is noticed over the range of $F$ used; this is more clearly seen in \cref{fig:Figure5} c) where $R/t=10$ is used. Although the difference is small at $\Delta(\lambda-1)=0.00075$, there is a clear trend that lower values of $F$ are stiffer, however, as figure d) shows, normalizing by the relative cell density ($\rho_{\textup{rel}}=A_{\textup{solid}}/A_{\textup{cell}}$) collapses the curves once again, with a $\Delta(\lambda-1)=0.00015$, indicating the majority of stiffness gain lies in the presence of more material. The reference value $\rho_{\textup{ref}}$ is taken from the hexagonal arrangement, $R/t=10$ and $F=0.9$, which is the curve corresponding to the greatest stretch in \cref{fig:Figure5}c. 

The influence of free wall fraction is largely explained by the associated change in relative density. After correcting for relative density, the responses of the three packings collapse considerably, although systematic differences remain. This indicates that topology exerts a secondary influence beyond the effect of relative density alone.

\subsection{Bilayer deformation}\label{sec:bilayerResults}
The single-layer results establish the central incompatibility: at the same pressure, rectangular and circular cells generally generate different longitudinal stretches. When the two tissues are bonded, this mismatch cannot be accommodated by uniform in-plane deformation and the composite bends. %A dehydrating oak leaf provided the qualitative motivation for this calculation, but is not used as quantitative evidence. 

\begin{figure}[htb]
    \centering
    \includegraphics[width=\linewidth]{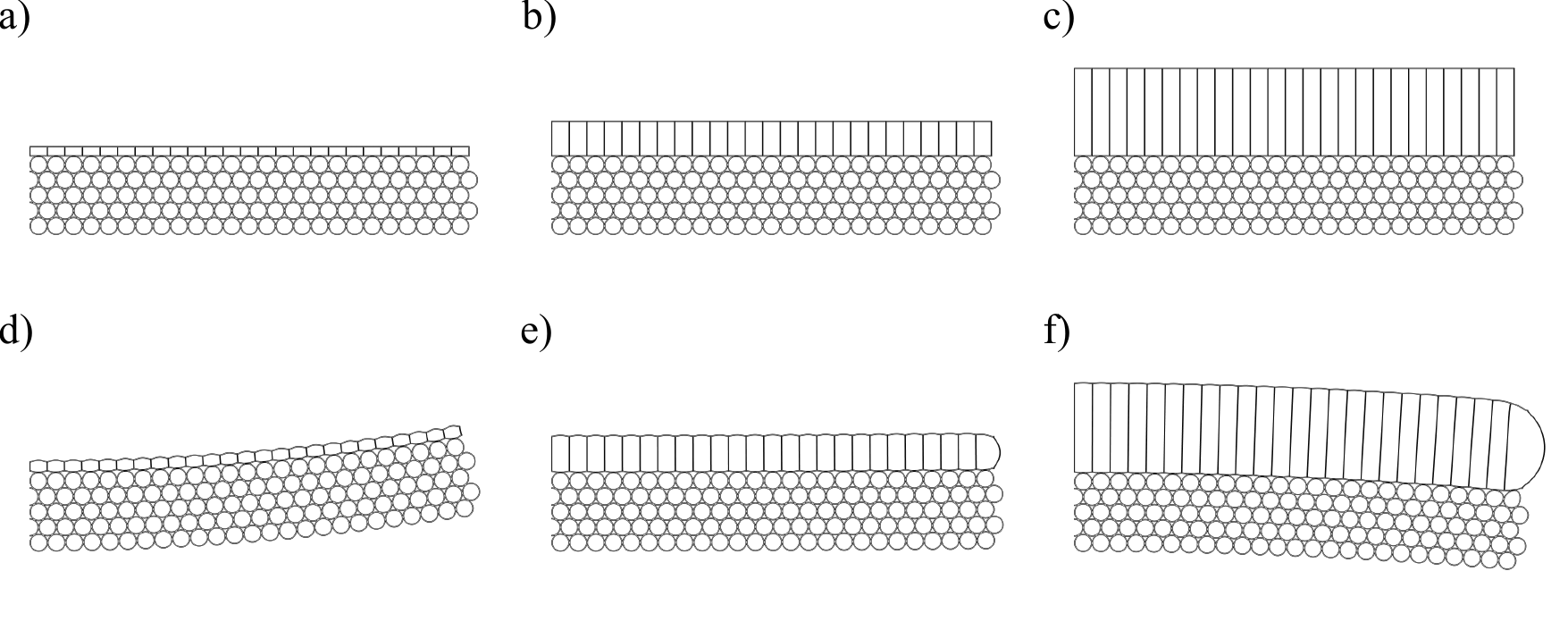}
    \caption{The bilayer with a triangular spongy mesophyll layer is shown in the undeformed configuration on top and deformed configuration on the bottom corresponding to an internal pressurization of $P/E=0.001$. Three different values of $\mathcal{A}$ for the palisade mesophyll are shown with $\mathcal{A}=0.9,0.25,0.1$ in a), b) and c), respectively. A positive curvature is observed for the high aspect ratio, a near-zero curvature for $\mathcal{A}=0.25$, and negative curvature for low values of the aspect ratio. 
    }
    \label{fig:Figure6}
\end{figure}

The bilayer models use the same material law and cellular geometries as the isolated-layer calculations, with perfect bonding at every interface. The left edge satisfies $u_x=0$, while one point additionally satisfies $u_y=0$ to remove rigid translation without constraining expansion or contraction along the y-axis. Each model contains 25 cells along its length to reduce the influence of boundary effects. The spongy layer contains five cells through the height to form a homogeneous tissue and reduce boundary effects. In contrast, the palisade layer has a single cell height as seen in \cref{fig:Figure6}. This choice is motivated by the anatomy of many leaves and by the need to allow the upper and lower walls to deform. The deformation of the bilayer away from the ends can be interpreted as an approximately homogeneous bending mode.

We consider all three spongy tissue arrangements introduced above with the parameters $F=0.8$, $R/t=10$, and $\nu=0.49$, and for the palisade we use aspect ratios $\mathcal{A}\in\{0.1,0.25,0.9\}$, and $R/t=10$. These cases are not intended as an exhaustive parameter sweep. They are selected to demonstrate positive, negative, and near-zero curvature and to test whether the sign of the deformation follows the mismatch between the free stretches of the two constituent layers. Comparing the stretches of the palisade cells in \cref{fig:Figure2} motivates the aspect ratio $\mathcal{A}=0.25$, which is indeed close to that of the spongy mesophyll in \cref{fig:Figure4} at $P/E=0.001$. In \cref{fig:Figure6}, the geometries are shown in both the undeformed and deformed configurations, where the deformed configuration corresponds to an internal pressure of $P/E=0.001$. It should be noted that while the square arrangement has flat walls in both the $x$- and $y$-direction which yields good contact between the layers for the transfer of the strain mismatch, the triangular and hexagonal arrangements do not. A small overlap is therefore introduced for these arrangements. The overlap is defined as half the thickness of the spongy cell wall.

We fit circular arcs to the midlines of each layer through the approach given in Appendix~\ref{App:Circularmidlinefits}. We note that analyzing the midlines can provide the transverse stretch from the change in spacing between neighbouring midlines, and the longitudinal stretch can be computed from the deformed arc length divided by the corresponding reference length.

\subsection{Timoshenko layered model}
The curvature arising from the pressurization of cellular solids is not a new discovery, and applications are seen in various fields such as soft actuators \cite{Guiducci2014,Mosadegh2014}, and in morphing wings\cite{Vos2011}.

The classical approach to bilayers with bending due to differential strains leads back to Timoshenko and his studies on bimetal strips for thermostats \cite{Timoshenko1925}. Timoshenko found that the curvature is found from the relationship

\begin{equation}\label{eq:Timoshenko}
    \kappa L_0=\frac{L_0}{h}\frac{6(1+r_h)^2}{3(1+r_h)^2+(1+r_h r_E)\left(r_h^2+\frac{1}{r_h r_E}\right)}\Delta\varepsilon_m.
\end{equation}
The strain mismatch between the layers is $\Delta\varepsilon_m=\lambda_1-\lambda_2$. The thickness and Young's modulus of layer $i$ are $h_i$ and $E_i$, respectively, with $i=1$ for the bottom layer and $i=2$ for the top layer. We introduced the following ratios $r_h=h_2/h_1$ and $r_E=E_2/E_1$ and $h=h_1+h_2$.

The strain mismatch may arise from thermal expansion, differential swelling~\cite{Lucantonio2014}, or pressure, as in the present study.

It is evident from \cref{eq:Timoshenko} that we need a description of the Young's modulus of the tissue. We know from other studies that Young's modulus, or more specifically the effective Young's modulus, of pressurized materials depends also on the pressure. That is, the structure may act stiffer or more compliant when internal pressure is applied. For stretching, the response may be either stiffer or weaker~\cite{Nilsson1958,Lacorre2024}, depending on the underlying assumptions, while in bending the effective Young's modulus typically increases\cite{Andersen2026}.

The effective Young's modulus is obtained through computational homogenization based on the Hill--Mandel macro-homogeneity principle, where the microscopic and macroscopic virtual work must be energetically consistent \cite{Hill1963,ZohdiWriggers2005,Kouznetsova2001,Saeb2016}. The virtual work per unit of current RVE area is given by

\begin{equation}
    \frac{\delta W}{A_{\mathrm{RVE}}}=\frac{1}{A_{\mathrm{RVE}}}
    \left(\int_{\Omega}\boldsymbol{\sigma}:\nabla_x\delta\mathbf{u}\,\mathrm{d}\Omega
    - P\,\delta A_{\mathrm{cav}}\right)
    =\bar{\boldsymbol{\sigma}}:\delta\bar{\mathbf{F}}\,\bar{\mathbf{F}}^{-1}.
\end{equation}
Here $\boldsymbol{\sigma}$ is the Cauchy stress tensor in the cell walls, $\delta\mathbf{u}$ is a virtual displacement, and $\bar{\mathbf{F}}$ is the macroscopic deformation gradient. All areas and integrations refer to the current configuration. We include the pressure contribution by treating the cavity as a phase with hydrostatic stress $-P\mathbf{I}$. The macroscopic, volume-averaged quantities are defined as $\bar{\cdot}_{\mathrm{RVE}}=\frac{1}{A_{\mathrm{RVE}}}\int_{\mathrm{RVE}} \cdot\, \mathrm{d}A_{\mathrm{RVE}}$. The macroscopic Cauchy stress is obtained as

\begin{equation}\label{eq:macro}
    \bar{\boldsymbol{\sigma}}=\frac{1}{A_{\mathrm{RVE}}}\left(\int_\Omega \boldsymbol{\sigma}\, \mathrm{d}\Omega - PA_{\mathrm{cav}}\mathbf{I} \right)\,,
\end{equation}
where $\Omega$ is the solid domain.

%\begin{equation}\label{eq:Hill}    
%\langle\sigma:\delta\varepsilon\rangle_\Omega=\langle\sigma\rangle_\Omega:\langle\delta\varepsilon\rangle_\Omega\,, 
%\end{equation}
%where the volume-averaged quantities are defined by     $\langle\cdot\rangle_\Omega=\frac{1}{|\Omega|}\int_\Omega \cdot\, \mathrm{d}\Omega$. The volume-average or macroscopic stress satisfies

%\begin{equation}\label{eq:macro}
%\langle\sigma_{ij}\rangle=\frac{1}{A_{\textup{RVE}}}\left(\int_\Omega \sigma_{ij}\,\mathrm{d}A - PA_{\mathrm{cav}}\,\delta_{ij}\right)\,.
%\end{equation}

%\Cref{eq:Hill} ensures energetic consistency between the macroscopic and microscopic descriptions of the representative volume element (RVE). 
%Note that in \cref{eq:macro} the pressurized cavity is treated as a phase contributing to the macroscopic stress through the term $PA_{\mathrm{cav}}\delta_{ij}$. All quantities are here treated in the current configuration, that is, $A_{\textup{RVE}}$, $A_{\mathrm{cav}}$ and the Cauchy stress tensor.

For the triangular and square spongy models, we use a full cell as the RVE; for the hexagonal model, we use two full cells. 
In both cases, periodic boundary conditions are imposed on paired contact boundaries, as illustrated in \cref{fig:Figure1}. These constraints are expressed through

\begin{equation}\label{eq:cp}
\mathbf{u}_{\mathrm{dst}} - \mathbf{u}_{\mathrm{src}}
= (\bar{\mathbf{F}}_{\mathrm{avg}}-\mathbf{I})\,(\mathbf{X}_{\mathrm{dst}}-\mathbf{X}_{\mathrm{src}})\,,
\end{equation}
where the displacement difference between corresponding points on the paired boundaries is prescribed by the average deformation gradient $\bar{\mathbf{F}}_{\mathrm{avg}}$ \cite{Kouznetsova2001}. The displacements of corresponding points on the destination and source boundary pairs are denoted as $\mathbf{u}_\mathrm{dst}$ and $\mathbf{u}_\mathrm{src}$, respectively. The boundary pairs are shown by the green arrows in \cref{fig:Figure1}.

To obtain effective measures of Young's modulus for the tissues under pressurization, we perform an analysis in two steps. In the first step, we apply the pressure in a sweep going from $P/E=0$ to $P/E=0.001$. For a prescribed pressure level, the cell is allowed to expand freely. The studies in Section~\ref{sec:circularResults} show isotropic expansion, and the corresponding average deformation gradient can be written as $\bar{\mathbf{F}}_{\mathrm{avg}}=\mathbf{I}+e_0\mathbf{I}$, where $e_0$ is determined from a global equation enforcing zero macroscopic stress. We enforce this in the $x$-direction, but check that it holds in the $y$-direction as well. We calculate $e_0$ at each pressure step in the sweep. In the second step of the study, we impose a small perturbation strain in the $x$-direction as $\varepsilon_{xx}$ on top of $e_0$ from step one. To enforce a macroscopic uniaxial stress state, the transverse strain $\varepsilon_{yy}$ is introduced as an additional global degree of freedom and determined from the condition that the macroscopic stress component $\bar{\sigma}_{yy}$ obtained from \cref{eq:macro} vanishes. That is, the cell is allowed to freely contract or expand in the transverse direction upon the application of the perturbation strain.
Note that the global equation on $e_0$ from step one is disabled in the second step; instead, the perturbation strain is applied to the state $e_0$ found in step one as $\bar{\mathbf{F}}_{\mathrm{avg}}=\mathbf{I}+e_0\mathbf{I}+\mathrm{diag}(\varepsilon_{xx},\varepsilon_{yy})$. The effective tangent Young's modulus is then obtained from

\begin{equation}\label{eq:eTan}
    E_x=\frac{\bar{\sigma}_{xx}}{\varepsilon_{xx}}\,,
\end{equation}
in the linearized response about the pressurized equilibrium state. We note that, in general, the tangent modulus is evaluated from the increment in macroscopic axial stress relative to the pressurized base state. In this case the stress after perturbation equals that increment because the free-expansion solve enforces $\bar{\sigma}_{xx}=0$ at each prescribed pressure. We note that $\varepsilon_{xx}$ is the increment in $\bar{\mathbf{F}}_{xx}$, which means it is measured relative to the original cell length. 

\begin{figure}[htb]
    \centering
    \includegraphics[width=\linewidth]{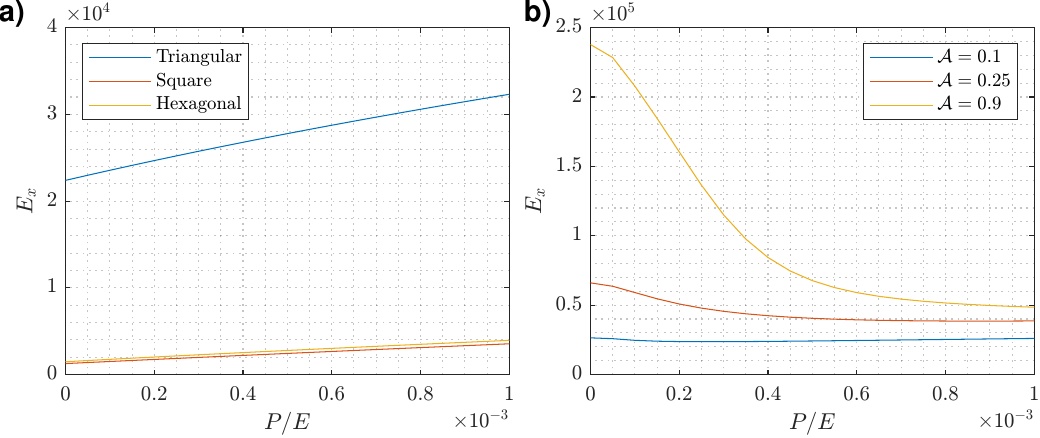}
    \caption{The effective Young’s modulus $E_x$ as a function of pressure for the different arrangements and cell types. The results are obtained for $R/t=10$ and $\nu=0.49$.
    a) The spongy cells for the different arrangements.
    b) The palisade cell for different aspect ratios $\mathcal{A}$. The higher aspect ratio is initially much stiffer due to the thicker walls, but a more significant drop is seen when the walls start bending upon pressurization.}
    \label{fig:Figure7}
\end{figure}

Repeating this procedure for all the pressure levels used in step one yields the effective axial Young's modulus $E_x$ as a function of pressure. The dependence of the effective Young's modulus on pressure, packing and relative density is shown in \cref{fig:Figure7} for $R/t=10$ and $\nu=0.49$.

The homogenized Young's moduli are verified through the reaction forces with $E_{\textup{f}x}=(N_x/h)/\varepsilon_{xx}$, which follows from Hooke's law and $\delta=FL/(EA)$, where $N_x$ is the reaction force per unit depth in the $x$-direction. The two estimates converge for sufficiently small perturbations. We obtained converged values at $\varepsilon_{xx}=10^{-5}$. 

For the rectangular cells, an analogous procedure is employed. However, since the top and bottom walls are free to expand, no global equation enforcing $\langle\sigma_{yy}\rangle=0$ is required in the second step.

\begin{figure}[htb]
    \centering
    \includegraphics[width=\linewidth]{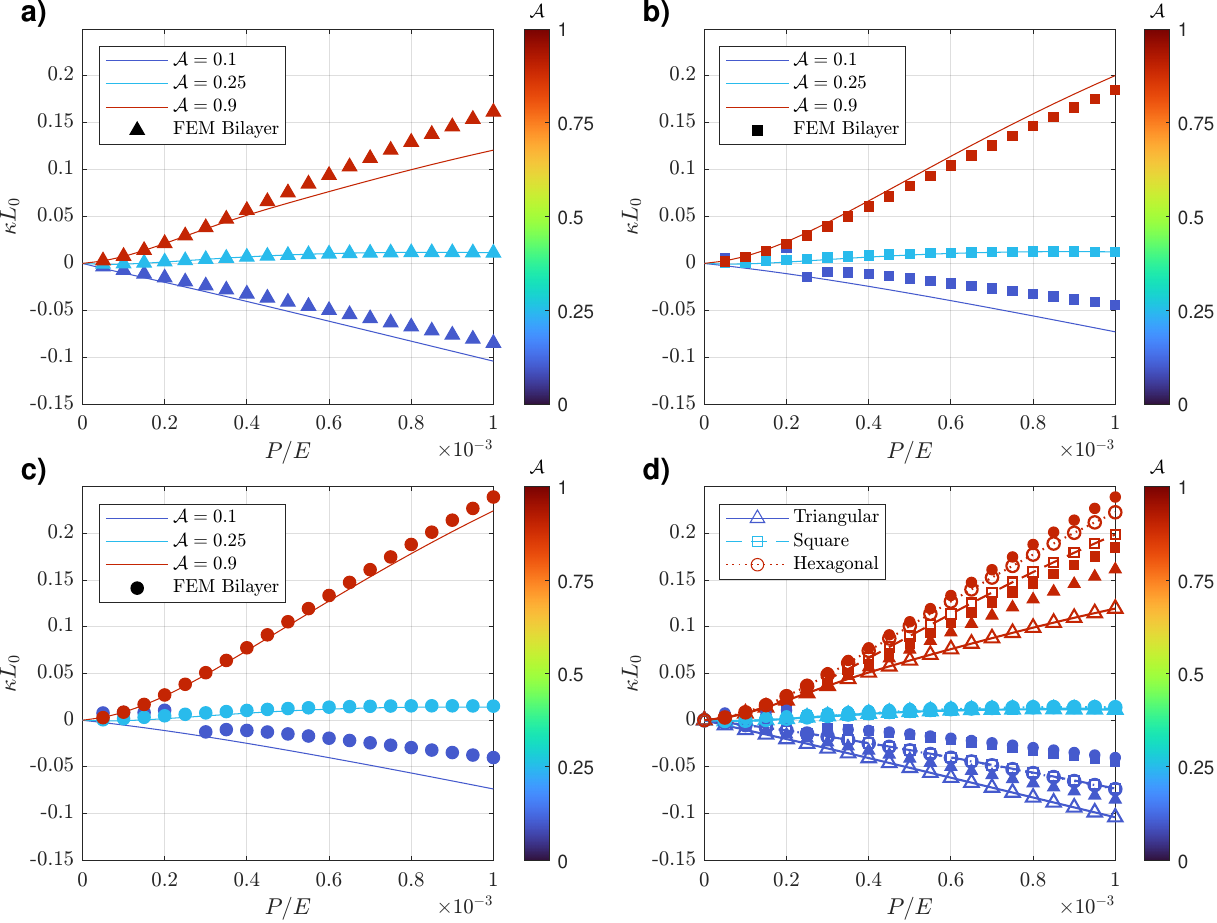}
    \caption{Non-dimensional curvature $\kappa L_0$ of the bilayers for $R/t=10$ and $\nu=0.49$. Colors indicate the palisade-cell aspect ratio $\mathcal{A}$. In (a)--(c), filled markers show finite-element results and solid lines show Timoshenko predictions using the reference layer thicknesses. The spongy arrangements are triangular in (a), square in (b), and hexagonal in (c). Panel (d) shows all three arrangements with the spongy-layer thickness updated to $h_{1\textup{u}}(P/E)=\lambda(P/E)h_1$ in the Timoshenko model. Filled markers show finite-element results, and open markers joined by lines show Timoshenko predictions.}
    \label{fig:Figure8}
\end{figure}

\Cref{fig:Figure8} compares the curvature predicted by \cref{eq:Timoshenko} with the curvature obtained by fitting circular arcs to the finite-element midlines (Appendix~\ref{App:Circularmidlinefits}). At $P/E=10^{-3}$, both models give the same bending direction in all nine configurations. For the triangular arrangement at $\mathcal{A}=0.9$, the finite-element result is $\kappa L_0=0.162$ and the Timoshenko prediction is about $0.121$. For the hexagonal arrangement at $\mathcal{A}=0.1$, the corresponding values are $-0.040$ and about $-0.074$. Using the finite-element values in \cref{tab:midlines,tab:midlinescub,tab:midlineshex} and reading the Timoshenko values from the plotted curves, the mean absolute difference in $\kappa L_0$ across the nine configurations at this pressure is approximately $0.017$ with either choice of spongy-layer thickness. Updating the spongy-layer thickness in \cref{fig:Figure8}(d) changes the predicted $\kappa L_0$ by at most about $0.002$ over the plotted pressure range. 

\subsection{Experimental observations of leaf curling}
\begin{figure}
    \centering
    \includegraphics[width=\linewidth]{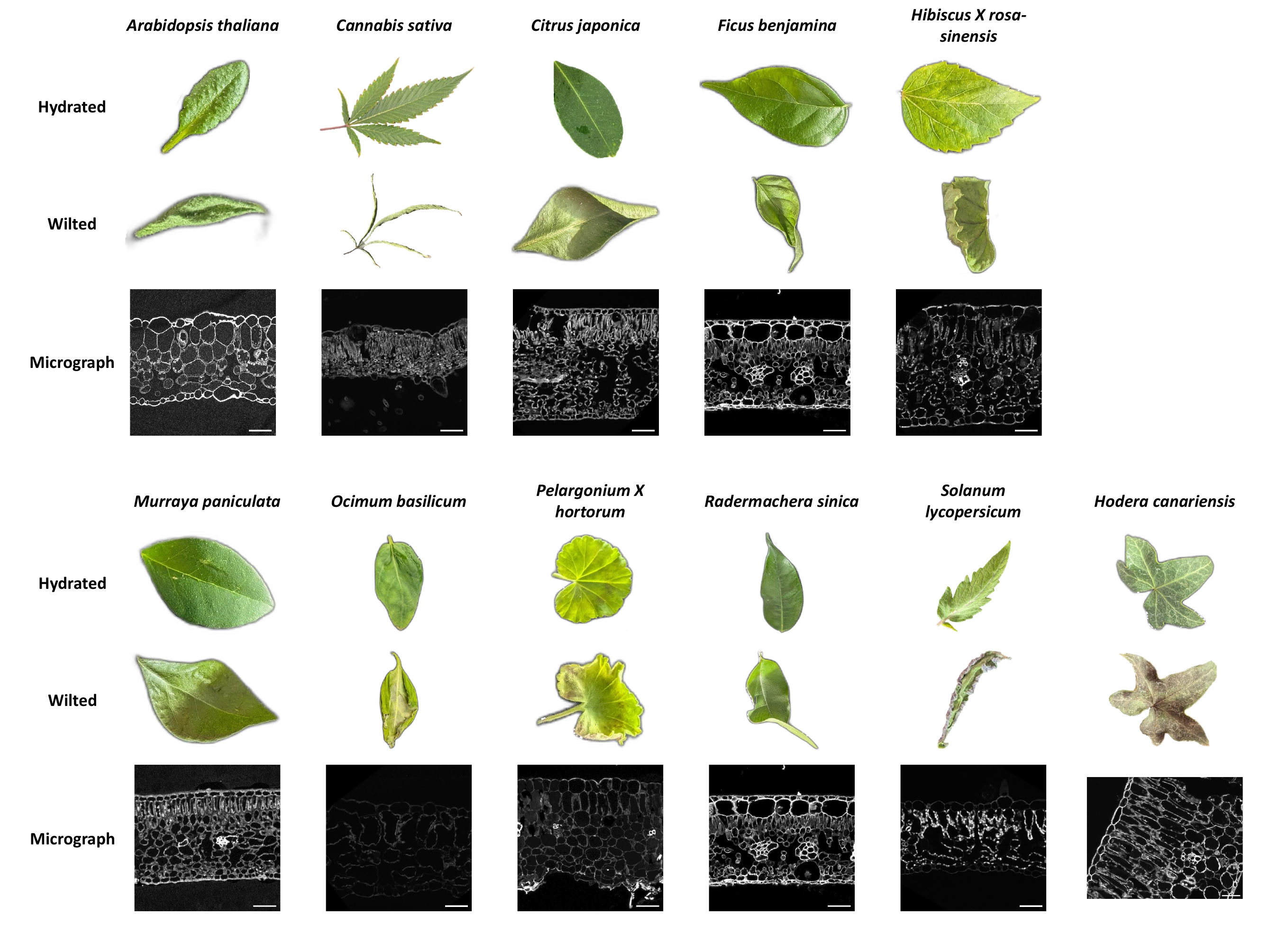}
    \caption{Overview of the leaves used in this study. The leaves are shown in the hydrated and wilted states along with a micrograph of the cross-section.}
    \label{fig:Figure9}
\end{figure}
We relate the proposed mechanical mechanism to the behavior of real leaves by examining leaves from eleven plant species during dehydration. The observations reveal distinct curling responses, with most leaves curling around the adaxial surface. In contrast, we see that \textit{Arabidopsis thaliana}, \textit{Ocimum basilicum}, and \textit{Cannabis sativa} curl towards the abaxial surface with dehydration. The leaves used are shown in \cref{fig:Figure9} in their hydrated and dehydrated states along with cross-sectional micrographs.

The measured aspect ratios of the palisade mesophyll are reported in \cref{tab:leaves}, where considerable differences between species are observed. Our analysis shows that \textit{Arabidopsis thaliana} and \textit{Ocimum basilicum} have relatively high aspect ratios of $\mathcal{A}=0.319$ and $\mathcal{A}=0.274$, respectively. \textit{Cannabis sativa} has a much lower aspect ratio of $\mathcal{A}=0.060$, yet exhibits the same curling direction during dehydration.

Assuming a reversible mechanical response, a decrease in the internal turgor pressure during dehydration would produce a curvature opposite to that predicted by our model for increasing pressure. This could explain the curling of \textit{Arabidopsis thaliana} and \textit{Ocimum basilicum}. However, the observation that \textit{Cannabis sativa} exhibits the same curling direction despite the substantially lower aspect ratio suggests that more than just mesophyll tissue influences leaf curling. 

These observations suggest that the curling of leaves cannot be predicted based solely on the aspect ratio of the palisade mesophyll. Although the numerical results demonstrate that differences in cellular architecture along with internal pressurization can cause bending in an idealized bilayer, the deformations observed for real leaves are also influenced by other structural components, including the epidermis and vascular tissues. The observations provide a qualitative biological context rather than a direct validation of the model. 

%Our study of eleven leaf species shows that most leaves tend to curl around their upper face when they experience dehydration. However, we saw that \textit{Arabidopsis thaliana}, \textit{Ocimum basilicum}, and \textit{Cannabis sativa} curve downwards when dried out. The first two species show aspect ratios above $\mathcal{A}\approx0.25$, which would indicate upward curvature with increasing pressure, but \textit{Cannabis sativa} has one of the lowest aspect ratios while still showing downward curvature. This highlights that other tissues such as the epidermis and veins may have significant influence as well. An overview of the leaves in their well-hydrated and dehydrated states along with micrographs of their cross-sections is found in \cref{fig:Figure9}. 

\section{Discussion}

Pressurizing a cell increases its lumen area, while the change in its longitudinal span depends on how its walls deform. This distinction is particularly clear for the rectangular palisade cells, whose free longitudinal strain under internal pressurization can change sign with cell aspect ratio. When the two layers are bonded, the relevant quantity is the difference between their free longitudinal strains at the same pressure. In the limit of small mismatch, \cref{eq:Timoshenko} predicts zero curvature when the free strains coincide and a reversal when their order is exchanged. This gives a simple way to locate a candidate crossover from the single-layer calculations.

The stiffnesses and thicknesses of the two tissue layers set the magnitude of the curvature of the leaf. At fixed free strain mismatch and positive layer moduli, changing the thickness ratio in \cref{eq:Timoshenko} changes the magnitude of bending while retaining its sign. An anatomical change that also alters the free strain of either layer can shift the crossover. This distinction matters when varying the palisade cell aspect ratio in the cellular model, since the geometry of the palisade cells and the thickness of the palisade layer may change together. Similarly, spongy cell packings with comparable free expansion can contribute differently to bending if their longitudinal tangent moduli differ.

The reduced model uses the incremental longitudinal response of each isolated layer about its pressurized equilibrium. Here the pressure is held fixed during the perturbation, which allows the lumen area to change. A sealed cell filled with a nearly incompressible fluid would respond under a different constraint. The loading conditions therefore matter when comparing the pressure dependence of the moduli with previous studies \cite{Nilsson1958,Lacorre2024}. The homogenized comparison also assumes that the isolated-layer response carries over to the bonded bilayer. Local deformation at the interface between the palisade and spongy tissues, such as bowing of the palisade walls against the adjoining spongy cells, is a possible source of departures from this approximation.

The two-dimensional model isolates a mechanism by which changes in turgor can bend the lamina. It suggests testing whether differences in palisade cell shape and in the relative thickness of the two tissues help explain differences in bending across leaves. The idealized spongy packings provide a controlled way to vary contact geometry. In a leaf, the pore space and connectivity are three-dimensional and heterogeneous, and the two tissues may have different free strains along different directions. Veins and the midrib also constrain the lamina and can redistribute these strains. Comparing leaf curvature and tissue geometry along and across the midrib during hydration changes would help establish when the bilayer mechanism dominates.

The observation of dehydration-induced curling in the leaves of eleven plant species illustrates both the potential relevance and the limitations of the proposed mechanism, where the observed curling directions cannot be explained by the aspect ratio of the palisade mesophyll alone. 

Finally, the same mechanism can be used in a pneumatic material. Cell geometry can set the free longitudinal strain of each layer under pressure, and the layer thicknesses and stiffnesses can then be selected to tune the curvature produced by that mismatch.

\enlargethispage{20pt}
\section*{Declaration of AI use}
Generative AI tools were used for language refinement, code assistance, and general scientific discussion during manuscript preparation. All analyses, derivations, interpretations, and conclusions were developed, verified, and approved by the authors, who assume full responsibility for the content of the manuscript.

\section*{Authors' contributions}
M.A.: conceptualization, methodology, formal analysis, writing - original draft, visualization; L.K.: validation, formal analysis, writing - review and editing, visualization; A.B.: writing - review and editing; C.B.: writing - review and editing, supervision;  A.G.: conceptualization, writing - review and editing, supervision; M.P.: conceptualization, methodology, writing - original draft, supervision.

\section*{Data accessibility}
Data for this article, including experimental and
numerical results, are available at Zenodo at
https://doi.org/10.5281/zenodo.25004993.

\begin{acknowledgments}
This work was supported by a Research Grant from HFSP (Ref.-
No: RGP010/2023).
\end{acknowledgments}
\newpage
\appendix

\section{Cell dimensional relationships}
\begin{table*}[ht]
\centering
\begin{tabular}{lrrrl}
\hline
Species & Cell Length (µm) & Cell Radius (µm) & R/L & Source \\ \hline
\textit{Solanum tuberosum} & 87.60 & 7.45 & 0.085 & \cite{Tsegaw2005} \\
\textit{Quercus muehlenbergii} & 142.00 & 8.50 & 0.060 & \cite{Sancho2011} \\
\textit{Arabidopsis thaliana} & 75.00 & 25.00 & 0.333 & \cite{Hoshino2019} \\
\textit{Arabidopsis thaliana} & 73.00 & 22.00 & 0.301 & \cite{Munekage2015} \\
\textit{Phaseolus vulgaris} var. Calima & 57.00 & 9.00 & 0.158 & \cite{Egesa2024} \\
\textit{Phaseolus vulgaris} var. Jamapa & 63.00 & 6.25 & 0.099 & \cite{Egesa2024} \\
\textit{Eucalyptus camaldulensis} & 64.30 & 4.85 & 0.075 & \cite{Sasaki2019} \\
\textit{Abies alba} & 79.90 & 14.15 & 0.177 & \cite{Wyka2007} \\
\textit{Picea abies} & 67.50 & 29.80 & 0.441 & \cite{Wyka2007} \\
\textit{Fagus sylvatica} & 33.80 & 11.75 & 0.348 & \cite{Wyka2007} \\
\textit{Acer pseudoplatanus} & 69.20 & 14.05 & 0.203 & \cite{Wyka2007} \\
\textit{Nothofagus pumilio} & 66.40 & 6.60 & 0.099 & \cite{Ivancich2012} \\
\textit{Syringa oblata} & 40.00 & 3.50 & 0.088 & \cite{Ding2014Diameters} \\
\textit{Lonicera maackii} & 30.00 & 2.50 & 0.083 & \cite{Ding2014Diameters} \\
\textit{Prunus yedoensis} & 24.00 & 2.25 & 0.094 & \cite{Ding2014Diameters} \\
\textit{Catharanthus roseus} & 72.00 & 15.00 & 0.208 & \cite{Nyman1977} \\
\textit{Viburnum dentatum} & 25.64 & 30.72 & 1.198 & \cite{BorsukAlecaM2025} \\
\textit{Viburnum furcatum} & 14.75 & 7.43 & 0.504 & \cite{BorsukAlecaM2025} \\
\textit{Viburnum jucundum} & 25.73 & 11.97 & 0.465 & \cite{BorsukAlecaM2025} \\
\textit{Viburnum opulus} & 23.38 & 14.42 & 0.617 & \cite{BorsukAlecaM2025} \\
\textit{Viburnum trilobum} & 20.08 & 11.41 & 0.568 & \cite{BorsukAlecaM2025} \\
\textit{Viburnum hartwegii} & 28.78 & 16.09 & 0.559 & \cite{BorsukAlecaM2025} \\
\textit{Viburnum japonicum} & 41.17 & 12.50 & 0.304 & \cite{BorsukAlecaM2025} \\
\textit{Viburnum lautum} & 29.14 & 13.78 & 0.473 & \cite{BorsukAlecaM2025} \\
\textit{Viburnum carlesii} & 43.60 & 7.50 & 0.172 & \cite{BorsukAlecaM2025} \\
\textit{Viburnum lantana} & 66.51 & 7.22 & 0.109 & \cite{BorsukAlecaM2025} \\
\textit{Viburnum tinus} & 103.39 & 9.25 & 0.089 & \cite{BorsukAlecaM2025} \\
\textit{Viburnum utile} & 85.79 & 6.64 & 0.077 & \cite{BorsukAlecaM2025} \\
\textit{Viburnum cinnamomifolium} & 46.46 & 9.50 & 0.204 & \cite{BorsukAlecaM2025} \\
\textit{Viburnum davidii} & 86.94 & 9.04 & 0.104 & \cite{BorsukAlecaM2025} \\
\textit{Viburnum propinquum} & 49.05 & 9.46 & 0.193 & \cite{BorsukAlecaM2025} \\ \hline
\textit{Arabidopsis thaliana} & 49.21 & 15.68 & 0.319 & Present study \\
\textit{Cannabis sativa} & 51.80 & 3.08 & 0.060 & Present study \\
\textit{Citrus japonica} & 24.02 & 3.20 & 0.133 & Present study \\
\textit{Ficus benjamina} & 23.59 & 4.59 & 0.195 & Present study\\
\textit{Hibiscus} $\times$ \textit{rosa-sinensis} & 50.30 & 8.03 & 0.160 & Present study\\
\textit{Murraya paniculata} & 35.88 & 4.49 & 0.125 & Present study\\
\textit{Ocimum basilicum} & 61.00 & 16.71 & 0.274 & Present study\\
\textit{Pelargonium} $\times$ \textit{hortorum} & 54.78 & 11.18 & 0.204 & Present study\\
\textit{Radermachera sinica} & 42.88 & 6.13 & 0.143 & Present study\\
\textit{Hedera canariensis} & 77.74 & 10.87 & 0.140 & Present study \\ 
\textit{Solanum lycopersicum} & 45.16 & 9.83 & 0.218 & Present study \\ \hline
\end{tabular}
\caption{Overview of palisade mesophyll cell dimensions across different plant species. The cell aspect ratio is defined as $R/L$, where $R$ denotes the cell radius and $L$ the cell length. Values are obtained from published studies and measurements conducted in the present study.}
\label{tab:leaves}
\end{table*}
\newpage

\begin{table*}[ht]
\centering
\begin{tabular}{@{}lllllll@{}}
\hline
Species & P, S & $A_{\textup{C}}$ & $R_{\textup{C}}$ & $T_{\textup{W}}$ & R/t & Source \\ \hline
\textit{Bauhinia galpinii} & P & 181.7 & 7.606 & 0.5426 & 14.02 & \cite{Grace2013} \\
\textit{Camellia sasanqua} & P & 1380 & 20.96 & 1.484 & 14.12 & \cite{Grace2013} \\
\textit{Helianthus annuus} & P & 575.6 & 13.54 & 0.6639 & 20.39 & \cite{Grace2013} \\
\textit{Lantana camara} & P & 420.1 & 11.56 & 1.055 & 10.96 & \cite{Grace2013} \\
\textit{Magnolia grandiflora} & P & 1114 & 18.83 & 1.734 & 10.86 & \cite{Grace2013} \\
\textit{Platanus racemosa} & P & 511.6 & 12.76 & 0.8146 & 15.67 & \cite{Grace2013} \\
\textit{Raphiolepis indica} & P & 495.8 & 12.56 & 1.174 & 10.70 & \cite{Grace2013} \\
\textit{Cercocarpus betuloides} & P & 205.3 & 8.085 & 1.081 & 7.477 & \cite{Grace2013} \\
\textit{Comarostaphylis diversifolia} & P & 585.3 & 13.65 & 1.406 & 9.707 & \cite{Grace2013} \\
\textit{Hedera canariensis} & P & 936.0 & 17.26 & 1.481 & 11.66 & \cite{Grace2013} \\
\textit{Heteromeles arbutifolia} & P & 441.8 & 11.86 & 1.177 & 10.08 & \cite{Grace2013} \\
\textit{Quercus agrifolia} & P & 267.6 & 9.230 & 1.226 & 7.532 & \cite{Grace2013} \\
\textit{Romneya coulterii} & P & 407.2 & 11.39 & 1.361 & 8.366 & \cite{Grace2013} \\
\textit{Salvia canariensis} & P & 362.7 & 10.74 & 0.9328 & 11.52 & \cite{Grace2013} \\
\textit{Bauhinia galpinii} & S & 563.3 & 13.39 & 1.152 & 11.62 & \cite{Grace2013} \\
\textit{Camellia sasanqua} & S & 1091 & 18.64 & 2.153 & 8.657 & \cite{Grace2013} \\
\textit{Helianthus annuus} & S & 294.8 & 9.687 & 0.5437 & 17.82 & \cite{Grace2013} \\
\textit{Lantana camara} & S & 278.6 & 9.417 & 1.088 & 8.656 & \cite{Grace2013} \\
\textit{Magnolia grandiflora} & S & 934.7 & 17.25 & 1.755 & 9.826 & \cite{Grace2013} \\
\textit{Platanus racemosa} & S & 174.7 & 7.458 & 0.8134 & 9.169 & \cite{Grace2013} \\
\textit{Raphiolepis indica} & S & 756.7 & 15.52 & 1.917 & 8.097 & \cite{Grace2013} \\
\textit{Cercocarpus betuloides} & S & 93.86 & 5.466 & 1.303 & 4.196 & \cite{Grace2013} \\
\textit{Comarostaphylis diversifolia} & S & 486.8 & 12.45 & 1.226 & 10.15 & \cite{Grace2013} \\
\textit{Hedera canariensis} & S & 730.5 & 15.25 & 1.772 & 8.606 & \cite{Grace2013} \\
\textit{Heteromeles arbutifolia} & S & 461.8 & 12.12 & 1.373 & 8.831 & \cite{Grace2013} \\
\textit{Quercus agrifolia} & S & 229.1 & 8.540 & 1.532 & 5.576 & \cite{Grace2013} \\
\textit{Salvia canariensis} & S & 184.5 & 7.664 & 0.9147 & 8.378 & \cite{Grace2013} \\
% \textit{Arabidopsis thaliana} & P & - & & 0.2513 & & \\
% \textit{Arabidopsis thaliana} & S & - & & 0.2337 & & \\
\hline
\end{tabular}
\caption{Table relating the wall thickness $T_{\textup{W}}$ to the cell radius $R_{\textup{C}}$ for different species and tissue types. The cell radius is calculated from the cell area $A_{\textup{C}}$ as $R_{\textup{C}}=\sqrt{A/\pi}$. The units are µm and µm$^2$ for lengths and areas respectively. P denotes palisade cells and S denotes spongy cells.}
\label{tab:Rt}
\end{table*}

\newpage

\section{Circular midline fits}\label{App:Circularmidlinefits}

We extract six material midlines crossing through the centers of the cells in both layers and fit them simultaneously to concentric circular arcs using the K\r{a}sa method\cite{Kasa1976}. The equation for midline $i$ is written as

\begin{align}
    x^2+y^2&=2ax+2by+c_i,\\
    c_i&=R_i^2-a^2-b^2,
\end{align}

which is linear in the unknown vector $\mathbf{q}=[a,b,c_1,\ldots,c_n]^\mathsf{T}$. The common centre $(a,b)$ enforces concentricity, consistent with the pure-bending approximation, and the fitted radius is $R_i=\sqrt{c_i+a^2+b^2}$. Only the central 80\% of each midline is included to reduce the influence of end effects. 
We quantify the fit by the pointwise relative radial residual
\begin{equation}
    \epsilon_i=\frac{\sqrt{(x_i-a)^2+(y_i-b)^2}-R_i}{R_i},
\end{equation}
and report the maximum root-mean-square relative residual across the midlines as a percentage
$\epsilon_{\mathrm{rms}}=\max_j\sqrt{\tfrac{1}{N_j}\sum_{i\in j}\epsilon_i^2}\times 100\%$.
Across
\cref{tab:midlines,tab:midlinescub,tab:midlineshex}, the largest value is $7.11\times10^{-3}\%$, and eight of the nine cases are below $2\times10^{-3}\%$. These small residuals support the
concentric circular-arc approximation. As an additional check on the concentricity, we evaluate the arc angle $\theta=S_i/R_i$ using the arc lengths $S_i$, for each midline, with the maximum relative deviation being $4.8\%$.

For a linear-elastic material in pure bending, the approximately linear
variation of the longitudinal stretch identifies the neutral axis from
$\lambda_x(Y)=1$, and the neutral axis coincides with the line of zero
stress and elastic strain. In the present prestressed problem,
$\lambda_x(Y)=1$ instead identifies the unchanged-length line: the
location where material lines experience no change of length. For
prestressed configurations this need not coincide with zero stress.

%The approximately linear variation of the longitudinal stretch through the thickness can usually identify the neutral axis from $\lambda_x(Y)=1$ when using linear elastic materials for pure bending. In these cases the neutral axis coincides with the location where stress/elastic strain is 0. 
%In our problem, $\lambda_x(Y)=1$ corresponds to the location where midlines would experience no changes to length. In these prestressed studies we cannot necessarily expect the stress to be zero at the neutral axis.

\begin{table}[h]
\centering
\begin{tabular}{llll}
\hline
Model              & Triangular             & Triangular             & Triangular \\ \hline
$\mathcal{A}$                 & 0.1             & 0.25            & 0.9             \\
(a,b) $[m]$             & $(4.21\times 10^{-3},-11.8)$ & $(3.81\times 10^{-2}, 89.5)$ & $(-1.66\times 10^{-3}, 6.3)$ \\
$R(y_0)$ $[m]$             & $11.8$           & $88.8$           & $6.19$           \\
$\kappa_0L$ $[-]$            & $-0.085$           & $0.0113$          & $0.162$           \\
$y_0 (\lambda=1)$  $[m]$    & $-0.0445$         & $0.661$           & $0.111$           \\
$\lambda_x(Y)$ $[-]$        & $1+0.0847Y$    & $1.01-0.0115Y$  & $1.02-0.165Y$    \\
$\lambda_y$  $[-]$          & $1.01$           & $1.02$           & $1.02$            \\
$R_i(Y)$  $[m]$             & $11.8+1.01Y$   & $89.5-1.02Y$   & $6.3-1.02Y$    \\
Max RMS/R $[\%]$ & $5.44\times 10^{-4}$        & $1.91\times 10^{-5}$        & $9.42\times 10^{-4}$        \\
$h_1$ (spongy) $[m]$              & $0.178$           & $0.178$           & $0.178$           \\
$h_2$ (palisade) $[m]$              & $0.200$           & $0.080$           & $0.022$          \\ \hline
\end{tabular}
\caption{Circular-arc fit for bilayers with a triangular spongy-cell arrangement. The center of the concentric arcs is $(a,b)$.
Here $Y$ is the reference through-thickness coordinate and $y_0$ is the line of unchanged length, where $\lambda_x=1$. The non-dimensional curvature $\kappa_0L$ is the product of the curvature and the undeformed length. The stretches in the $x$ and $y$ directions are denoted as $\lambda_x$ and $\lambda_y$, respectively. Note that $\lambda_x$ depends on the $Y$-coordinate. The thicknesses of the spongy and palisade layers are $h_1$ and $h_2$, respectively. 
%\textcolor{red}{Morten: add units for $(a,b)$, $R$, $\kappa$, $y_0$, $H_s$, and $H_p$, and state the curvature sign convention.}
}
\label{tab:midlines}
\end{table}

\begin{table}[h]
\centering
\begin{tabular}{llll}
\hline
Model              & Square                   & Square             & Square            \\ \hline
$\mathcal{A}$                 & 0.1                   & 0.25            & 0.9            \\
(a,b) $[m]$             & ($-1.21\times10^{-5}$, $-22.9$) & ($7.87\times10^{-2}$, $82.3$) & ($8.06\times10^{-4}$, $5.51$) \\
$R(y_0)$ $[m]$             & $22.5$                 & $81.7$           & $5.41$          \\
$\kappa_0L$ $[-]$            & $-0.0444$                & $0.0122$          & $0.185$          \\
$y_0 (\lambda=1)$ $[m]$     & $-0.379$                & $0.591$           & $0.106$          \\
$\lambda_x(Y)$ $[-]$        & $1.02+0.0447Y$          & $1.01-0.0129Y$    & $1.02-0.190Y$   \\
$\lambda_y$ $[-]$           & $1.01$                 & $1.02$           & $1.03$          \\
$R_i$ $[m]$              & $22.9+1.01Y$         & $82.3-1.02Y$   & $5.52-1.03Y$   \\
Max RMS/R $[\%]$ & $6.48\times10^{-4}$              & $8.3\times10^{-5}$        & $1.68\times10^{-3}$       \\
$h_1$ (spongy) $[m]$             & $0.200$                 & $0.200$           & $0.200$          \\
$h_2$ (palisade) $[m]$              & $0.200$                 & $0.080$           & $0.022$        \\ \hline 
\end{tabular}
\caption{Circular-arc fit for bilayers with a square spongy-cell arrangement. Symbols are defined in \cref{tab:midlines}.}
\label{tab:midlinescub}
\end{table}

\begin{table}[h]
\centering
\begin{tabular}{llll} \hline
Model              & Hexagonal               & Hexagonal             & Hexagonal            \\ \hline
$\mathcal{A}$                 & 0.1               & 0.25            & 0.9            \\
(a,b) $[m]$  & $(-7.66\times10^{-3}, -25.5)$ & $(5.95\times10^{-2}, 66.6)$ & $(6.96\times10^{-3}, 4.29)$ \\
$R(y_0)$ $[m]$             & $25$                & $66.1$           & $4.18$          \\
$\kappa_0L$ $[-]$       & $-0.04$              & $0.0152$          & $0.239$          \\
$y_0 (\lambda=1)$ $[m]$  & $-0.479$            & $0.486$           & $0.108$          \\
$\lambda_x(Y)$ $[-]$        & $1.02+0.04Y$      & $1.01-0.0176Y$    & $1.03-0.246Y$   \\
$\lambda_y$ $[-]$          & $1.01$             & $1.02$           & $1.02$           \\
$R_i$ $[m]$              & $25.5+1.01Y$     & $66.6-1.02Y$   & $4.29-1.02Y$   \\
Max RMS/R $[\%]$ & $1.42\times10^{-3}$          & $1.14\times10^{-4}$        & $7.11\times10^{-3}$       \\
$h_1$ (spongy) $[m]$              & $0.178$             & $0.178$           & $0.178$          \\
$h_2$ (palisade) $[m]$              & $0.200$             & $0.080$           & $0.022$      \\ \hline   
\end{tabular}
\caption{Circular-arc fit for bilayers with a three-neighbour hexagonal spongy-cell arrangement. Symbols are defined in \cref{tab:midlines}.}
\label{tab:midlineshex}
\end{table}

\newpage

\bibliography{sorsamp}% Produces the bibliography via BibTeX.

\end{document}